\documentclass[groupedaddress,superscriptaddress,reprint,nofootinbib,amsmath,amssymb,aps,physrev,floatfix]{revtex4-2} 
\pdfoutput=1
\usepackage[T1]{fontenc}
\usepackage[utf8]{inputenc}
\usepackage{newtxtext}
\usepackage[libertine]{newtxmath}
\usepackage{xcolor}
\usepackage{graphicx}
\usepackage[normalem]{ulem}

\usepackage[citecolor=blue,colorlinks=true,pdfusetitle,pdfauthor={Michio Tateno, Omar Saleh},pdfsubject={},pdfkeywords={Phase separation, pattern formation, chemical reaction}]{hyperref}

\begin{document}
\title{Measuring nonequilibrium statistics in one-dimensional \\ diffusion-limited coagulation of droplets}

\author{Michio Tateno}
\email[Correspondence email address: ]{mtateno@ucsb.edu}
\affiliation{Materials Department, University of California Santa Barbara, Santa Barbara, California 93106, USA}

\author{Omar A. Saleh}
\email[Correspondence email address: ]{saleh@ucsb.edu}
\affiliation{Materials Department, University of California Santa Barbara, Santa Barbara, California 93106, USA}
\affiliation{Physics Department, University of California Santa Barbara, Santa Barbara, California 93106, USA}

\date{\today} 

\begin{abstract}
Diffusion-limited coagulation reactions, $A+A\to A$, are a paradigmatic nonequilibrium process in which fluctuations invalidate mean-field descriptions in one dimension (1D). The `Empty Interval Method' provides relevant analytical predictions, but its experimental verification remains limited to population-level kinetics. 
Here, we experimentally realize a 1D coagulation system using Brownian droplets confined to a cylindrical tube and directly resolve particle-level growth dynamics and spatial statistics. 
The mean droplet size and mean interdroplet spacing grow as a power-law with time 
with exponents well captured by a first-passage-time picture incorporating a size-dependent droplet mobility. 
The distribution of gaps between neighboring droplet surfaces collapses onto a Rayleigh-type form, as predicted for the 1D point-particle coagulation problem, and independent of droplet concentration. 
A transformation of the gap statistics based on mass conservation further quantitatively reproduces the observed droplet-size distribution. 
In contrast to the point-particle theory, however, we observe an additional suppression of long-wavelength density fluctuations. 
Our results provide a particle-resolved experimental test of nonequilibrium statistics in 1D diffusion-limited coagulation and demonstrate how mass conservation and finite particle size modify fluctuation-dominated reaction dynamics.
\end{abstract}

\maketitle

{\it Introduction} --- The behavior of a system of particles undergoing irreversible, diffusion-limited reactions constitutes a prototypical nonequilibrium process that has resisted exact, closed-form solutions~\cite{privman1997nonequilibrium,chou2011non}. 
An exception is found in the work of Doering and ben-Avraham~\cite{doering1988interparticle, doering1989diffusion, ben1998complete}, who provided an exact analytical framework, called the Empty Interval Method (EIM), for the simple `coagulation' reaction, $A+A\to A$, when restricted to one dimension (1D), and when the constituent $A$ particles are point-like (with the coagulation reactants and products having identical diffusion constants, $D$). 
This theory predicts that particle number density will decay as $N\sim t^{-1/2}$ in the long-time limit, notably distinct from the $N\sim t^{-1}$ behavior predicted for mean-field two-body reactions~\cite{meakin1988scaling,van1989upper}. 
The $-1/2$ exponent has been experimentally verified in studies of the merging dynamics of excitons in 1D systems~\cite{privman1997nonequilibrium,kroon1993diffusion,allam2013measurement,tamai2014one,ma2015influences,shi2025annihilation}. 
A fundamental feature of the EIM derivation is the spatial structure of the particles, including the distribution of interparticle distances, which is driven by the non-equilibrium reactions to hold a relatively peaked (monodisperse) shape. These higher-order statistics have not, to our knowledge, been experimentally verified. 

Two liquid droplets that undergo coalescence are an obvious example of an irreversible coagulation reaction. Further, 1D droplet arrangements occur in various natural and engineering contexts, lending applied interest to the problem. 
For example, there are studies of droplets confined in microchannels~\cite{bremond2008decompressing, shono2021emergence, shono2024periodic}; droplets formed via condensation and coalescence on fibers or wires~\cite{briscoe1991droplet,haefner2015influence,schwarzwalder2023experimental,lee2022multiple}; droplets localized along grooves, scratches, or chemically patterned lines on solid substrates~\cite{steyer1990growth, baratian2018breath, narhe2004nucleation, dyett2018coalescence, sehgal2002pattern}; and biomolecular droplets ('condensates') trapped on fibers or biopolymers like DNA~\cite{setru2021hydrodynamic,morin2022sequence,mangiarotti2024biomolecular}. 
Droplet growth in 1D geometries has been extensively studied in the presence of deterministic driving forces, including evaporation–condensation processes, flow, gravity, and capillary migration (see e.g., Refs.~\cite{briscoe1991droplet,rose1967mechanism,schwarzwalder2023experimental,lee2022multiple,dyett2018coalescence}). But diffusion-limited droplet coagulation has not yet been experimentally investigated. 

Here, we experimentally explore the structure and dynamics of droplets confined to 1D by creating DNA droplets inside a thin capillary tube. Sedimentation confined the droplets to the bottom of the tube, allowing their diffusion only along its length. 
We carried out wide-field microscopic observation of systems initially consisting of more than 1,000 droplets, and tracked droplet trajectories and coalescences over 24 hours. 
This allowed us to generate precise estimates of the dynamics of droplet number, size, and structure.

We interpret these measurements in light of the EIM theory. A central difference from the point-particle model is that droplets grow upon coalescence and consequently exhibit size-dependent mobility.
We show that this effect causes the measured decay of droplet number, $N\sim t^{-0.35}$, to be slower than the $t^{-1/2}$ prediction, and account for it using a first-passage-time scaling argument.
Finite particle size also modifies the spatial statistics: the center-to-center spacing distribution agrees with the EIM-predicted Rayleigh form only in the dilute limit, and deviates at higher droplet densities. However, we find that at high densities, the Rayleigh form agrees with the data when instead analyzing the distribution of surface-to-surface gaps between droplets.
Combined with mass conservation, these gap statistics also quantitatively predict the droplet-size distribution.
Finally, the two-point density correlation agrees with the EIM prediction in the dilute regime, while the structure factor shows an additional suppression of long-wavelength fluctuations, suggesting a role of mass conservation in generating large-scale correlations.
Overall, the work presented here provides a broad experimental data set that thoroughly explores previously-untested aspects of the EIM theory, particularly showing how realities of particle size and mass conservation lead to deviations from the idealizations of the model, thus advancing understanding of an important class of nonequilibrium systems.


\begin{figure}
\centering
\includegraphics[width=0.48\textwidth]{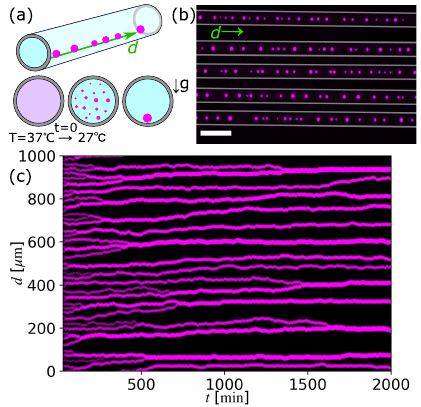}
\caption{
Overview of the experiment: 
(a) Schematic of experimental protocol: Solutions containing phase-separating DNA nanoparticles are prepared in capillary tubes at 37°C, above the melting temperature ($\approx$30-33°C). The sample is quenched to 27°C at time $t=0$. Upon quenching, droplets form in the bulk then sediment to the lowest point of the tube, aligning in one-dimension along an axis, $d$. 
(b) Fluorescent microscopy is used to image 1D droplet patterns. Sample chambers are constructed that contain 5 side-by-side capillary tubes, increasing data throughput; superimposed gray lines show the approximate boundaries of each tube. Long distance information is obtained by rapidly acquiring images along the length of the tubes and stitching images together laterally. Scale bar: $200 \mu\mathrm{m}$. $t=1440 \mathrm{min}$. The end-to-end length of each tube in the entire image is approximately $5,000 \mu \mathrm{m}$; the displayed image is a cropped section (see SI Sec. I for the original image~\cite{SI}). 
(c) An example of an intensity kymograph, i.e. the fluorescent intensity in the $(t,d)$ plane, constructed from one section of one tube. Collision and coalescence processes through droplet Brownian motion are visible. 
In panel (b) and (c), an experiment at $(\phi_v, R_{\mathrm{tube}})=(2.8\%, 50\mu\mathrm{m})$ is shown. 
}
\label{fig:fig1}
\end{figure}

{\it Results} --- 
We investigated the temporal evolution of 1D droplet patterns using a droplet system composed of DNA nanoparticles~\cite{biffi2013phase,wilken2023spatial,tateno2026two}.  
The droplet melting temperature ranged from 30 to 33°C over the particle concentration range used in this study (2.5--10~$\mu\mathrm{M}$). Samples contained Tris-HCl buffer and NaCl. 
The samples were sealed in cylindrical capillary tubes (inner radius $R_{\mathrm{tube}}=50$ or $100~\mu \mathrm{m}$; Vitrocom, CV1017 and CV2033) and incubated at 37°C. 
The capillary tubes were coated with polyacrylamide to prevent droplet adhesion to the walls, thereby allowing free, long-term Brownian motion of the droplets, resulting in collision and coalescence.
At time $t=0$, the samples were transferred to a temperature-controlled microscope stage set to 27°C; as this was below the melting temperature ($30-33$°C), phase separation was initiated~(Fig.~\ref{fig:fig1}(a)).
Initially, droplet formation was observed throughout the capillary; then, within one hour, all droplets had sedimented to form a 1D pattern (Fig.~\ref{fig:fig1}(b)).  These dynamics were monitored using an epifluorescence microscope (Nikon Ti2-E). Approximately five tubes were measured simultaneously, and of each tube were stitched together to achieve long-range observation beyond the size of a single field of view (Fig.~\ref{fig:fig1}(a)). Droplets positions and radii were tracked for more than 24 hours. This approach enabled us to measure the dynamic size statistics of roughly a thousand droplets, at varying droplet volume fractions, $\phi_v$, and tube sizes $R_{\mathrm{tube}}$. 
Further experimental details are provided in the Supplementary Information (SI) Sec.~I~\cite{SI}.

\begin{figure}
\centering
\includegraphics[width=0.5\textwidth]{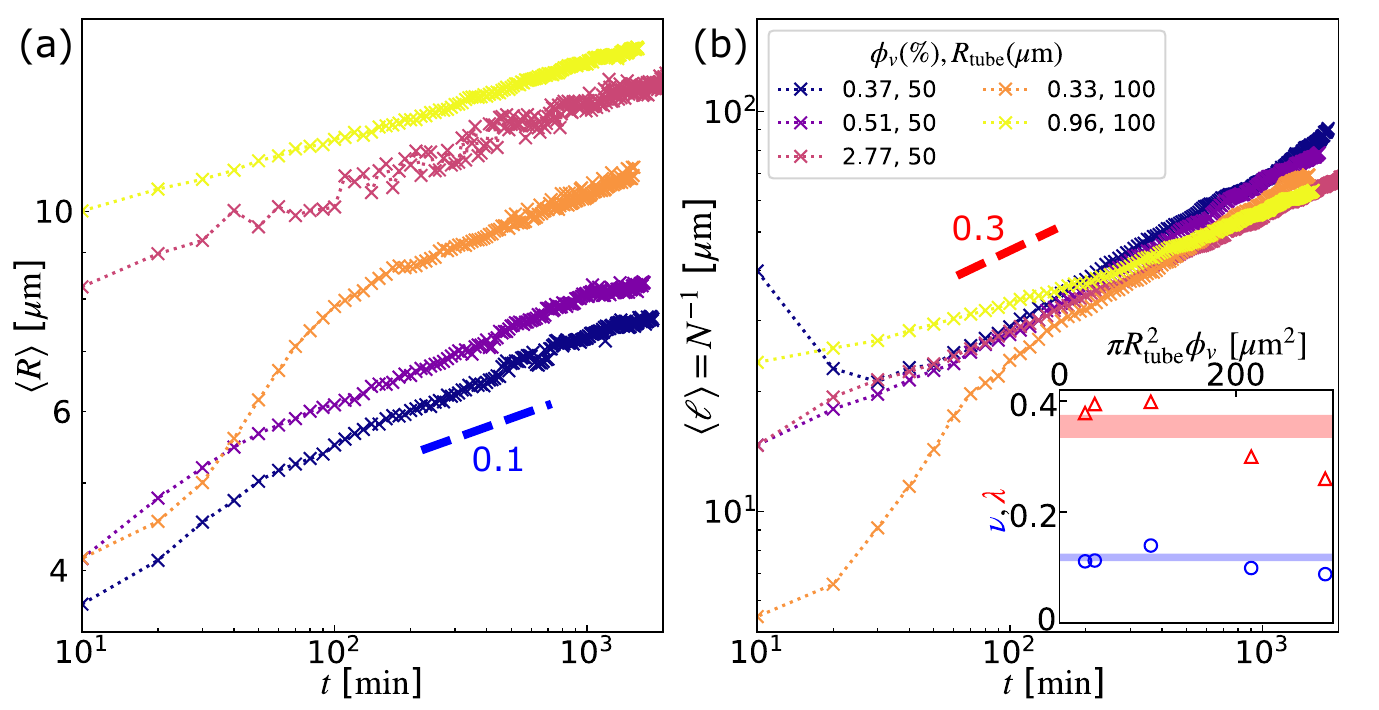}
\caption{
Growth kinetics of droplet patterns: the evolution of (a) the mean radius, $\langle R \rangle$, and (b) the mean distance between neighboring droplets,$\langle \ell \rangle$, are shown for five independent trajectories with various combinations of $(\phi_v, R_{\mathrm{tube}})$. 
The inset in panel (b) shows the growth exponents $\nu$ and $\lambda$ estimated for each trajectory, plotted against the linear mass density $\pi R_{\mathrm{tube}}^2 \phi_v$. Red and blue shaded regions represent, respectively, the predictions for $\nu$ and $\lambda$ for the range $\gamma=2-3$ (Eq.~\ref{eq:exponent_1D3D}). 
}
\label{fig:fig2}
\end{figure}

Droplets underwent Brownian motion along the length of the tube, occasionally colliding and coalescing with their neighbors (Fig.~\ref{fig:fig1}(c)). 
Both the droplet size, $R$, and the center-to-center distance between neighboring droplets, $\ell$, increased with time (Fig.~\ref{fig:fig2}). Particularly, the mean values increased as power laws, $\langle R \rangle \propto t^\nu$ and $\langle \ell \rangle \propto t^\lambda$, with exponents $\nu \approx 0.1 \pm 0.03 $ and $\lambda \approx 0.35 \pm 0.05$ (see the SI Sec.~II~\cite{SI} for a detailed explanation regarding the estimation of these exponents).
The exponents weakly decreased at higher droplet volume fractions (inset, Fig.~\ref{fig:fig2}(b)).
That $\nu \neq \lambda$ differs from the standard collision-coalescence laws of $\nu = \lambda = 1/3$, which assume droplets freely diffuse in 3D space~\cite{smoluchowski1916drei,binder1976statistical,onuki2002phase}; this shows the significant effect of 1D confinement on droplet growth.

Classic treatment of droplet Brownian coarsening in 3D is based on Smoluchowski's coagulation model~\cite{smoluchowski1916drei,binder1976statistical,onuki2002phase}, which predicts the number density of droplets, $N$, decays according to two-body kinetics,
\begin{equation}
    \frac{dN}{dt} = -\frac{1}{2}KN^2,
\label{eq:N_2body}
\end{equation}
where the reaction rate $K$ is determined within a mean-field (3D diffusion-capture) framework and treated as effectively constant; consequently, $N\propto t^{-1}$ for large $t$. Conservation of droplet volume imposes $\langle R \rangle^3 N = \mathrm{const.}$, leading to the well-known result $\langle R \rangle \propto t^{1/3}$.
The mean-field assumption implies that the particles are sufficiently mixed (i.e.~randomized), and the success of the model in describing Brownian particle systems indicates this assumption holds in 3D. 

In contrast, in a 1D system, particles retain their neighbors until a collision event occurs, meaning the system is not mixed. 
This aspect has been studied in detail theoretically by Doering and ben-Avraham~\cite{doering1988interparticle, doering1989diffusion, ben1998complete}, for the diffusion-limited reaction $A + A \to A$ involving point particles confined to 1D with a diffusion constant $D$. 
Using their Empty Interval Method (EIM), the asymptotic prediction for the mean spacing is  $\langle \ell \rangle = \sqrt{8Dt}$, implying that the process is rate-limited by the first-passage time ($\approx \langle \ell \rangle^2/D$) for diffusion across the characteristic inter-particle spacing. Thus, the 1D number density $N$ follows $N=\langle \ell \rangle^{-1} \propto t^{-1/2}$. 

Our experimental results show an even slower growth rate (exponent $\lambda \approx 0.35 <1/2$). 
We attribute this difference to the finite size of the droplets, and particularly the size-dependent mobility.
Assuming a relatively monodisperse droplet size distribution (later justified by data), we take each particle to have $D \propto \langle R \rangle^{-\gamma}$;
$\gamma = 1$ corresponds to the Stokes-Einstein relation.
Conservation of total droplet volume in the 1D space leads to $\langle R \rangle^3 \propto \langle \ell \rangle$~\cite{briscoe1991droplet}. This formulation facilitates the extraction of scaling exponents: 
\begin{equation}
    \langle \ell \rangle \propto t^{\frac{3}{6+\gamma}}, \quad \langle R \rangle \propto t^{\frac{1}{6+\gamma}}. 
\label{eq:exponent_1D3D}
\end{equation}
These exponents are similar to those measured when $\gamma$ is around $2 -3$ (inset, Fig.~\ref{fig:fig2}(b)). 
If the mobility is size-independent ($\gamma=0$), the EIM prediction $\langle \ell \rangle \propto t^{1/2}$ is recovered.

The inferred values of the exponent governing size-dependent mobility, $\gamma \approx 2-3$, are validated by direct analysis of the 1D mean square displacement (MSD) of droplets. MSD traces grow linearly with time, and analysis of the slope shows a pronounced deceleration of diffusion with larger $R$, consistent with $\gamma \gtrsim 2$ (see SI Sec.~III~\cite{SI}). 
The value $\gamma\approx2$ observed in the more dilute samples is consistent with the enhanced hydrodynamic drag expected for a sphere diffusing in close proximity to a flat surface, as described by Faxén-type wall corrections (see SI). We attribute the larger $\gamma$ to the curvature of the tube. 

\begin{figure}
\centering
\includegraphics[width=0.48\textwidth]{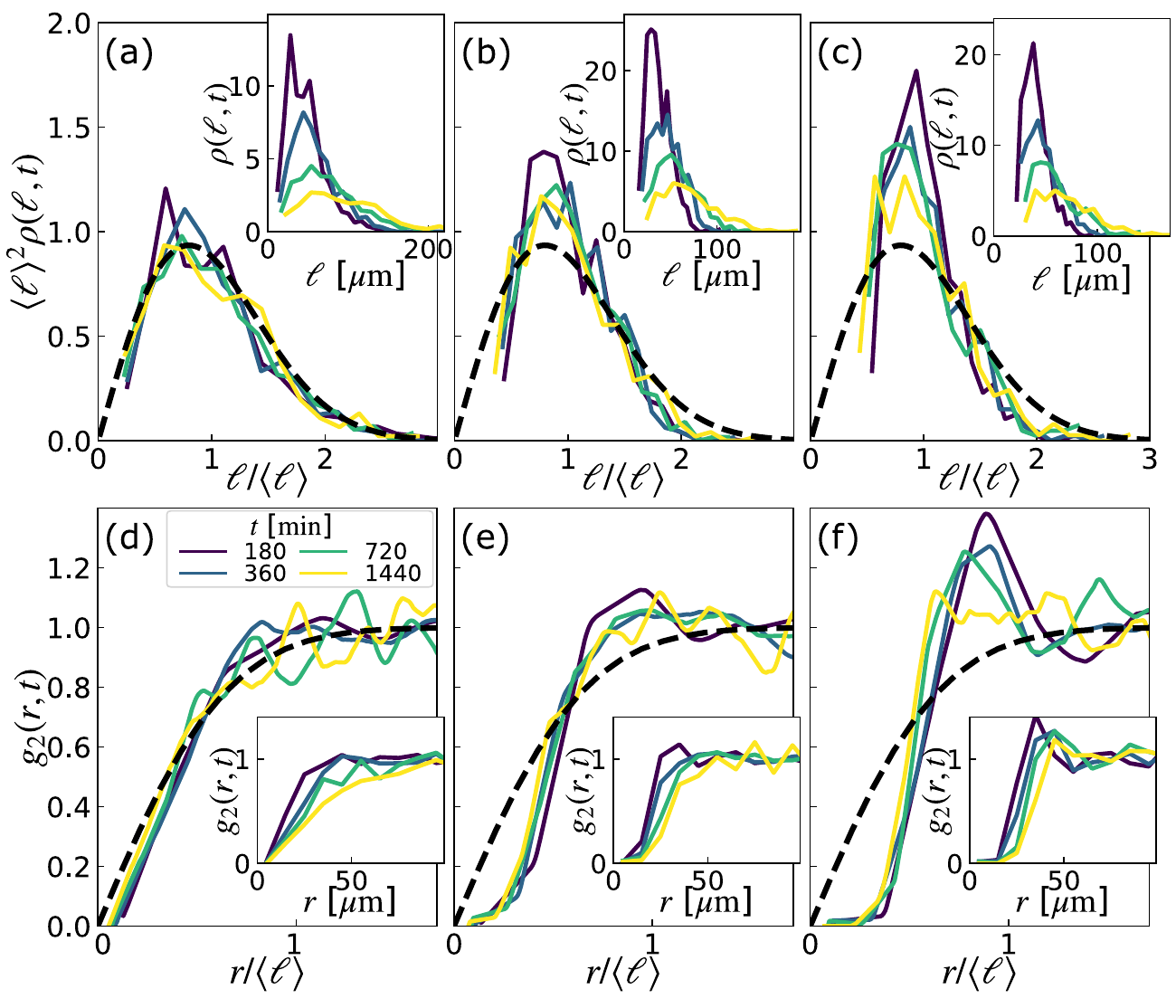}
\caption{
(a-c) Time evolution of droplet spacing distributions $\rho(\ell,t)$ for, respectively, $(\phi_v,R_{\mathrm{tube}})=(0.37\%,50~\mu\mathrm{m}), (0.33\%, 100~\mu\mathrm{m})$ and $(0.96\%,100~\mu\mathrm{m})$. 
The inset and main panel are the results before and after the dynamic scaling (Eq.~\ref{eq:rho_ell_scaling}).
(d-f) The two-point correlation function $g_2(r,t)$ for the same data sets. In all panels, dashed lines are the exact EIM solutions for point-particle systems ((a-c): Eq.~\ref{eq:RayleighDist}; (d-f) Eq.~\ref{eq:g2})
}
\label{fig:fig3}
\end{figure}

To investigate these models in more detail, we consider the distribution of interparticle spacings per unit length, $\rho(\ell,t)$ (where $\int \rho d\ell = N$). 
Particularly, we make the dynamic-scaling ansatz,  
\begin{equation}
    \langle \ell \rangle^2 \rho(\ell ,t) = f(\ell/\langle \ell \rangle).
\label{eq:rho_ell_scaling}
\end{equation}
where $f$ is a time-independent master curve. The $\langle \ell \rangle^2 $-factor comes from the constraint that the first moment of $\rho$, $\int \ell \rho(\ell,t) d\ell$ is time-independent (more specifically, it equals unity because the sum of spacings coincides with the system size). The scaling ansatz is successful, as its application causes the collapse of our data (Fig.~\ref{fig:fig3}(a)-(c)):

The master curve for the most dilute experiment (Fig.~\ref{fig:fig3}(a)) agrees well with the exact solution from the EIM theory~\cite{doering1988interparticle, doering1989diffusion}: 
\begin{equation}
    f_{\mathrm{EIM}}(x)=\frac{\pi}{2} x \exp(-\frac{\pi}{4} x^2)
\label{eq:RayleighDist}
\end{equation}
This Rayleigh-type distribution indicates a suppression of short spacings (i.e.~as $x\rightarrow 0$, $f_{\mathrm{EIM}}\propto x \rightarrow 0$), which are preferentially removed from the distribution due to interparticle coalescence. 

We cross-checked the short-distance ordering of droplets by calculating the two-point correlation function, and comparing to the EIM prediction ~\cite{ben1998complete}: 
\begin{equation}
    g_2(r,t)=1 - e^{-2\xi^2} + \sqrt{\pi} \xi e^{-\xi^2} \operatorname{erfc}(\xi),
\label{eq:g2}
\end{equation}
where $\xi=r/\langle\ell\rangle$.
The data match the prediction when the droplets are dilute (Fig.~\ref{fig:fig3}(d)).
To the best of our knowledge, this is the first experimental demonstration of the higher order statistics of the EIM predictions. 
While it makes intuitive sense for a point-particle theory to agree with experiments on finite-sized droplet in the dilute limit, $\langle R \rangle/ \langle \ell \rangle \rightarrow 0$, the agreement is not  trivial due to the experimental dependence of $D$ on $\langle R \rangle$.

At higher droplet concentrations, the master curves deviate from the theoretical predictions (Fig.~\ref{fig:fig3}(b,c) and (e,f) for $f_{\mathrm{EIM}}$ and $g_2$, respectively). 
In the most dense case, oscillation in $g_2$ is visible, which resembles the behavior of molecular liquids (see e.g., Refs~\cite{cui2002equilibrium,lin2009quasi,santos2016concise}); this gradually attenuates over time as the concentration decreases through the progression of coagulation. 
The EIM model is derived by considering the behavior of empty intervals, i.e. segments of the 1D system that are free of particles, and analyzing the diffusive behavior across such intervals that precedes collision and coagulation. 
For a system of point particles, the typical empty interval coincides with the center-to-center interparticle distance, $\ell $. 
This is no longer the case in a system with finite-size droplets. Instead, a natural extension is to assume that the empty intervals correspond to the gap width, $w$, between the interfaces of neighboring droplets. 

\begin{figure}
\centering
\includegraphics[width=0.5\textwidth]{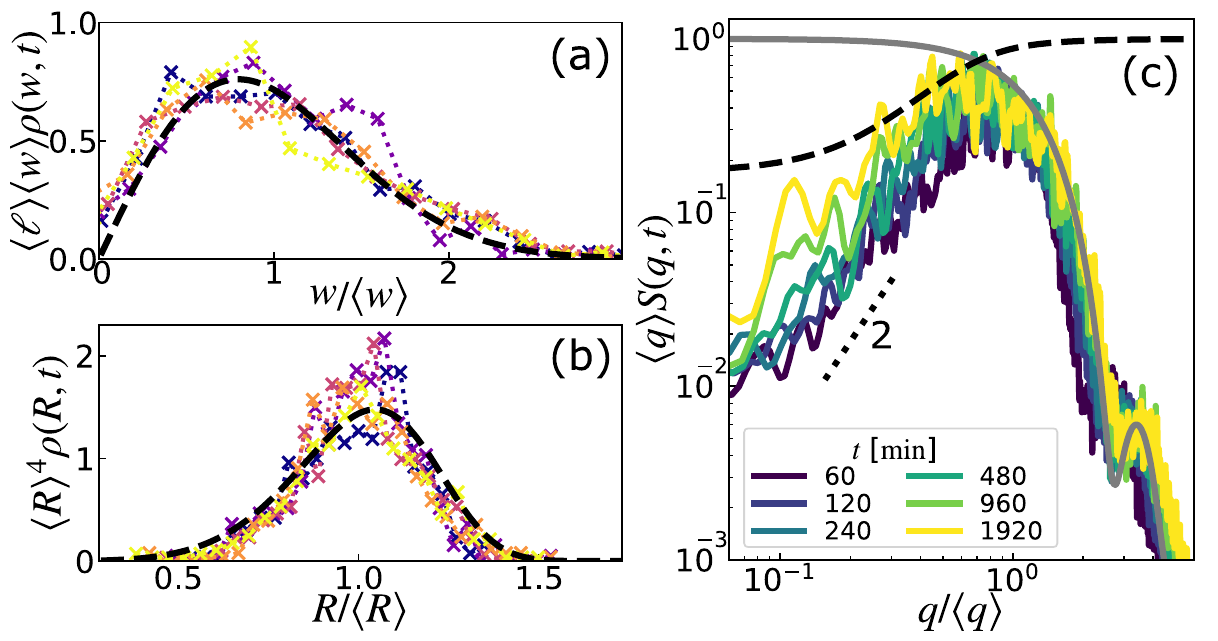}
\caption{
Dynamic scaling analysis for (a) gap distribution $\rho(w,t)$ and (b) radius distribution $\rho(R,t)$. 
Results are shown for five different trajectories at $t=720$ min. Color scheme is common to Fig.~\ref{fig:fig2}. 
The dashed lines in panels (a) and (b) show Eq.~\ref{eq:RayleighDist} and Eq.~\ref{eq:Rayleigh_R}, respectively. 
(c) The time-dependent structure factor for $(\phi_v,R_{\mathrm{tube}})=(2.77\%, 50\mu\mathrm{m})$ The solid line is the form factor prediction based on data in panel (b). The dashed line is the analytical expression obtained from Eq.~\ref{eq:g2} (see the SI Sec.~IV~\cite{SI} for their expression and the results for other trajectories). 
}
\label{fig:fig4}
\end{figure}

To test this, we define the gap width as $w = \ell - R_{\mathrm{left}} - R_{\mathrm{right}}$ for pairs of adjacent droplets with radii $R_{\mathrm{left}}$ and $R_{\mathrm{right}}$ and apply the following dynamic scaling: 
\begin{equation}
    \langle \ell \rangle \langle w \rangle \rho(w ,t) = f(w/\langle w \rangle).
\label{eq:rho_gap_scaling}
\end{equation}
The normalization prefactor here $\langle \ell \rangle \langle w \rangle$,  differs from that in Eq.~\ref{eq:rho_ell_scaling} ($\langle \ell \rangle^2$) because, while the first moment of $\rho(\ell,t)$ is unity (meaning the spatial coverage of spacings is 100\%), the first moment of $\rho(w,t)$ is the gap fraction, $\phi_w \equiv \langle w \rangle / \langle \ell \rangle$. 
Defined in this way, all experimental data (across different concentrations) collapse onto a single curve and, furthermore, this curve is consistent with the Rayleigh distribution (Fig.~\ref{fig:fig4}(a)). 
This supports the assumption that $w$, rather than $\ell$ is the relevant parameter in finite-size systems.

Another crucial difference from the EIM model is that the particles in our system are polydisperse in size. 
Interestingly, the droplet-size distribution $\rho(R,t)$ exhibits data collapse (Fig.~\ref{fig:fig4}(b)) under the standard dynamic-scaling ansatz for conserved total droplet volume:
\begin{equation}
    \langle R \rangle^4 \rho(R,t) = h(R/\langle R \rangle).
\label{eq:rho_R_scaling}
\end{equation}
Remarkably, the data collapse is observed not only across different times but also across different concentrations.
In general, larger droplets have undergone more coagulation events and are therefore expected to be associated with larger local gaps (see Fig.~\ref{fig:fig1}(c)). 
Motivated by this correlation and the volume-conservation relation
$\langle R\rangle^3\propto\langle\ell\rangle=\langle w\rangle/\phi_w$,
we introduce the empirical scaling correspondence
$R^3\propto w$ and transform the gap distribution $f_{\mathrm{EIM}}$ into the corresponding droplet-size distribution $h$.
This yields
\begin{equation}
h_{\mathrm{EIM}}(x)=\frac{3\pi}{2}\mu^6x^5
\exp\left(-\frac{\pi}{4}\mu^6x^6\right),
\label{eq:Rayleigh_R}
\end{equation}
where
$\mu=\int_0^\infty z^{1/3}f_{\mathrm{EIM}}(z)dz
=(\frac{4}{\pi})^{1/6}\Gamma(\frac{7}{6})\approx0.95$. This parameter-free prediction agrees well with our experimental results (Fig.~\ref{fig:fig4}(b)).

Finally, we consider the long-range order of the 1D droplet pattern by examining the scattering function $S(q,t)$, as shown in Fig.~\ref{fig:fig4}(c). The data at different time points are organized according to the 1D dynamic-scaling form
\begin{equation}
    \langle q \rangle S(q,t) = s(q/\langle q \rangle), 
\label{eq:Sq_scaling}
\end{equation}
where $\langle q \rangle (t)$ is the normalized first moment of $S(q,t)$. The high-$q$ behavior is consistent with the droplet-size statistics shown in Fig.~\ref{fig:fig4}(b): the signal is well described by the form factor (gray curve) of spheres, when accounting for the observed droplet-size polydispersity and the 2D projection of 3D spherical droplets (gray line, Fig.~\ref{fig:fig4}(c)).

The structure factor shows a strongly-suppressed hyperuniform-like low-$q$ signal that follows an approximate power-law dependence with an exponent of $1$--$2$ (see SI Sec.~IV~\cite{SI} for results for other trajectories), in contrast to the plateau expected for a random Poisson distribution. The exact expression for $s$ in the EIM model can be obtained from the Fourier transform of $g_2$ (Eq.~\ref{eq:g2}); it approaches a finite constant as $q\rightarrow0$ (dashed curve, Fig.~\ref{fig:fig4}(c)). Note that the low-$q$ behavior probes the large-$r$ asymptotics of $g_2(r)\rightarrow1$, rather than the short-range regime corresponding to suppression of closely-spaced droplets, and the main variation of $g_2$ (occurs in Fig.~\ref{fig:fig3}). Thus, the low-$q$ behavior reveals long-range correlations that are not resolved by our real-space measurements. 
Similar behaviors have been reported in a variety of nonequilibrium systems involving mass conservation~\cite{tomita1991preservation, hexner2017noise, wilken2023spatial, de2024hyperuniformity, maire2025hyperuniformity}, suggesting a possible connection between the observed low-$q$ behavior and the mass-conservation constraint in our system. Formulating this connection within a 1D coagulation-reaction framework represents an interesting direction for future research.

{\it Summary} --- 
In this study, we experimentally investigate the Brownian collision and coalescence of droplets confined within a 1D tube. 
We show that the mean droplet size and mean interdroplet spacing grow as power laws, with exponents well described by a first-passage-time picture that accounts for the droplets' size-dependent mobility. 
Furthermore, the corresponding statistical distributions exhibit data collapse consistent with dynamic scaling. The gap distribution is quantitatively described by Rayleigh-type statistics, while a transformation incorporating the finite size of the droplets further reproduces the observed droplet-size distribution.
These results provide an experimental realization of the nonequilibrium statistics of the 1D $A+A\to A$ reaction~\cite{doering1988interparticle, doering1989diffusion, ben1998complete} and, more broadly, add an experimentally accessible example to the class of 1D nonequilibrium systems in which fluctuations and spatial correlations play an essential role in the collective dynamics; see, e.g., Refs.~\cite{nagaya2004experimental,takeuchi2010universal,lemoult2016directed}.

Although the 1D diffusion-limited coagulation reaction is a canonical model in nonequilibrium statistical mechanics, previous experimental tests in exciton systems have only measured population-level kinetics~\cite{privman1997nonequilibrium,kroon1993diffusion,allam2013measurement,tamai2014one,ma2015influences,shi2025annihilation}. 
By comparison, quasi-1D colloidal systems at thermal equilibrium have been characterized at the particle level, with their spatial statistics directly compared with analytical predictions for 1D equilibrium fluids~\cite{cui2002equilibrium,lin2009quasi,santos2016concise}. 
In contrast, our measurements of 1D droplet patterns provide access to nonequilibrium, reaction-driven spatial statistics, including the Rayleigh-type spacing distribution and the two-point density correlation function. 
Furthermore, to the best of our knowledge, this is the first study on the coagulation dynamics of Brownian droplets confined in 1D, whereas previous experimental research has focused on droplet growth processes driven by deterministic forces~(see e.g., Refs.~\cite{briscoe1991droplet,rose1967mechanism,schwarzwalder2023experimental,lee2022multiple,dyett2018coalescence}).

Our system provides a new framework for 1D reactions by introducing fundamental practical features that go beyond conventional models. While standard $A+A\rightarrow A$ models treat the reaction product as a point particle identical to the reactants, droplet coalescence is subject to mass conservation. This distinction not only slows the dynamics through size-dependent mobility, but also manifests in a pronounced suppression of large-scale density fluctuations. Remarkably, the normalized surface-to-surface gap distribution remains close to the Rayleigh form predicted for the point-particle problem even at high droplet densities, where finite particle size substantially deforms the center-to-center spacing distribution. The persistence of this simple scaling form far beyond the dilute point-particle limit is therefore nontrivial and suggests a robust emergent organization of the gap statistics whose microscopic origin remains unclear. Furthermore, at high droplet densities, the two-point correlation function exhibits oscillations reminiscent of those observed in molecular liquids. 
Understanding how such finite-size spatial ordering can coexist with robust Rayleigh-type gap statistics and strongly suppressed large-scale density fluctuations presents an intriguing problem for nonequilibrium coagulation, potentially involving the interplay between mass conservation, finite particle size, and reaction-induced depletion zones.

{\it Acknowledgments} --- This work was supported by the MRSEC Program of the National Science Foundation under Award No. DMR 2308708. M.T. was supported by a JSPS Overseas Research Fellowship (ID No. 202360006) and a Gordon and Betty Moore Foundation postdoctoral fellowship


\bibliographystyle{apsrev4-2}
\bibliography{biblio}

\clearpage
\onecolumngrid 

\begin{center}
  \textbf{\large Supplementary Information for ``Measuring nonequilibrium statistics in one-dimensional diffusion-limited coagulation of droplets''}\\[0.5cm]
  Michio Tateno$^{1}$ and Omar A. Saleh$^{1,2}$\\
  \small{\textit{$^{1}$Materials Department, University of California Santa Barbara, Santa Barbara, California 93106, USA}}\\
  \small{\textit{$^{2}$Physics Department, University of California Santa Barbara, Santa Barbara, California 93106, USA}}
\end{center}
\vspace{0.5cm}

\setcounter{equation}{0}
\setcounter{figure}{0}
\setcounter{table}{0}
\setcounter{section}{0}
\setcounter{page}{1}
\makeatletter
\renewcommand{\theequation}{S\arabic{equation}}
\renewcommand{\thefigure}{S\arabic{figure}}
\renewcommand{\thetable}{S\arabic{table}}
\renewcommand{\thesection}{\Roman{section}} 

\renewcommand{\theHequation}{S\arabic{equation}}
\renewcommand{\theHfigure}{S\arabic{figure}}
\renewcommand{\theHtable}{S\arabic{table}}
\renewcommand{\theHsection}{S\Roman{section}}
\makeatother

\section{Experimental methods} 

\noindent
{\bf Sample preparation and microscopy}---
In this study, we used X-shaped DNA nanoparticles~\cite{biffi2013phase} to investigate the Brownian collision--coalescence dynamics of DNA droplets under 1D confinement. The particles were prepared by annealing the oligonucleotides listed in Table~\ref{tab:sequence} from $95\,^{\circ}\mathrm{C}$ at a cooling rate of $0.5\,^{\circ}\mathrm{C}\,\mathrm{min}^{-1}$. A 10~mM Tris-HCl buffer was used throughout the preparation and observation procedures, and the final samples contained 250~mM NaCl and $0.1w\%$ Pluronic. The DNA particle concentration was varied from 2.5 to 10~$\mu\mathrm{M}$, over which the droplet melting temperature was approximately $30$--$33\,^{\circ}\mathrm{C}$ for this concentration range.

\begin{table}[b]
\centering
\caption{{\bf List of ssDNA sequences used for X-shaped nanoparticles.} Sticky-end sequences responsible for phase separation are highlighted in magenta. An asterisk (*) marks the location of fluorescent labeling. Approximately $10\%$ of oligos were labeled using either Cy3 or Cy5 fluorophore.}
\label{tab:sequence}

\fontsize{12pt}{12pt}\selectfont 

\begin{tabular}{|c|l|}
\hline
\textbf{Name} & \textbf{Sequence (5' $\rightarrow$ 3')} \\
\hline
X1 & \texttt{\textcolor{magenta}{CGATCGA}CTACTATGGCGGGTGATAAAAACGGGAAGAGCATGCCCATCG} \\
\hline
X2 & \texttt{\textcolor{magenta}{CGATCGA}CGATGGGCATGCTCTTCCCGAACTCAACTGCCTGGTGATACG} \\
\hline
X3 & \texttt{\textcolor{magenta}{CGATCGA}CGTATCACCAGGCAGTTGAGAACATGCGAGGGTCCAATACCG} \\
\hline
X4 & /*/\texttt{\textcolor{magenta}{CGATCGA}CGGTATTGGACCCTCGCATGAATTTATCACCCGCCATAGTAG} \\
\hline
\end{tabular}
\end{table}

\begin{figure*}
\centering
\includegraphics[width=1.0\textwidth]{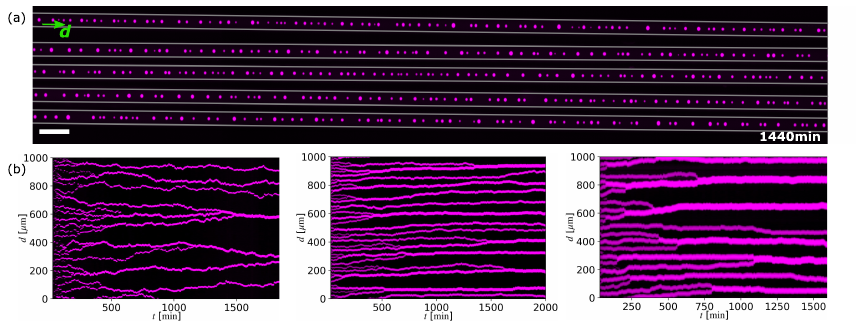}
\caption{
{\bf Microscopy imaging.} 
(a) Whole microscopic image of a 1D droplet pattern. Dynamical statistics on the droplet pattern are acquired over a wide field of view, using simultaneously imaging four-six capillary tubes and stitching the images together laterally. The gray lines are overlaid to visualize the location of tubes. 
Trajectory at $(\phi_v, R_{\mathrm{tube}})$ $=(2.8\%, 50\mu\mathrm{m})$ is shown. Scale bar: $200 \mu\mathrm{m}$. 
(b) Intensity kymograph from a micrograph along the coordinate $d$, for three experiments: 
$(\phi_v$[\%], $R_{\mathrm{tube}}$ [$\mu\mathrm{m}$] $)=(0.37,50), (2.77, 50)$ and $(0.96,100)$ (left to right). 
}
\label{sfig:wholeTubes}
\end{figure*}

The samples were loaded into PAM-coated cylindrical capillary tubes with an inner radius of $R_{\mathrm{tube}}=50$ or $100~\mu\mathrm{m}$ (Vitrocom, CV1017 and CV2033). The tubes were cut to a length of approximately 20~mm. Four to six tubes were aligned in parallel on a glass slide, sealed with UV-curable adhesive, and incubated at $37\,^{\circ}\mathrm{C}$. At $t=0$, the samples were transferred to a microscope stage maintained at $27\,^{\circ}\mathrm{C}$ (Okolab), thereby initiating phase separation. The subsequent dynamics were observed using an epifluorescence microscope (Nikon Ti2-E). Sedimentation of the droplets toward the bottom of the capillary became apparent after approximately $t=20-40$~min, at which point the sample was brought into focus and time-lapse imaging was initiated. Images were acquired using a $10\times$ objective at $\Delta t = 10$ min intervals for at least 24~h. Each image contained $2424\times2424$ pixels with pixel size $\Delta x=0.67\mu \mathrm{m}$. Four adjacent fields of view were stitched together to obtain a large-area image covering approximately $L\approx5~\mathrm{mm}$ along each capillary (Fig.~\ref{sfig:wholeTubes}(a)). With 4--6 capillaries analyzed in parallel, the total observation length was therefore approximately $(4$--$6) \times L$. This provided statistics over more than 1,000 droplets at early times ($t\approx1~\mathrm{h}$) and still at least several hundred droplets at late times ($t>24~\mathrm{h}$). 
This large data set enabled statistically robust characterization of both population-level kinetics and the evolving distributions of droplet size and spacing~(Fig.~\ref{sfig:wholeTubes}).

\noindent
{\bf Particle tracking and data analysis}---
Droplet tracking was performed directly from the original 2D fluorescence microscopy images. Details of the particle-detection and tracking procedure are provided in our previous work, Ref.~\cite{tateno2026two}. This analysis yielded the 2D position and radius of each droplet, $(X_n,Y_n,R_n)$. The droplet volume fraction was calculated as $\phi_v=(\sum_n\frac{4\pi}{3} R_n^3)/(\pi R_{\mathrm{tube}}^2 L)$. The measured $\phi_v$ remained virtually unchanged throughout the observation period, except at very early times when sedimentation was still relevant. In the main text, each experimental trajectory is labeled by the pair $(\phi_v,R_{\mathrm{tube}})$.

\begin{figure*}
\centering
\includegraphics[width=0.5\textwidth]{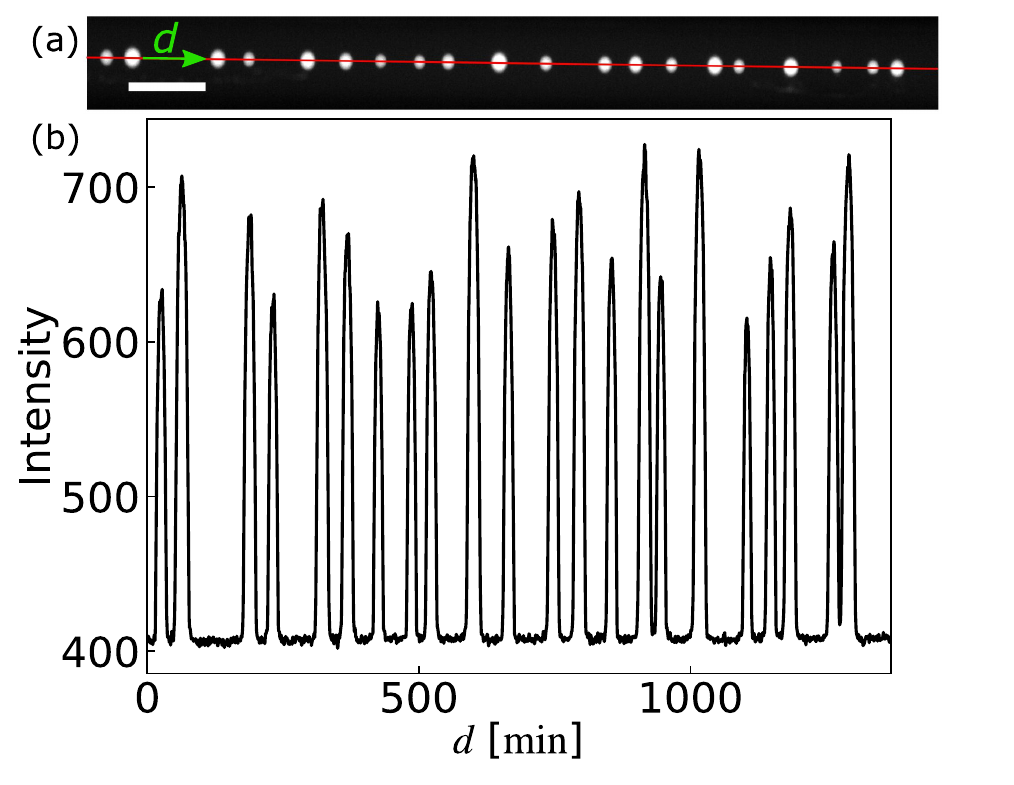}
\caption{
{\bf Construction of the 1D fluorescence-intensity field.} 
(a) Representative 2D image of a droplet array together with the fitted longitudinal axis of the capillary (coordinate $d$). Scale bar $100\mu \mathrm{m}$. 
(b) The 1D fluorescence-intensity profile $I(d,t)$ along the coordinate $d$. 
}
\label{sfig:intensity1D}
\end{figure*}

For each capillary, the droplet positions $(X_n,Y_n)$ were fitted to a straight line (Fig.~\ref{sfig:intensity1D}(a)), which was used both to assign droplets to individual capillaries and to define the longitudinal axis of each 1D droplet array. The 2D droplet positions were then projected onto this axis $d$, yielding the 1D coordinate $\chi_n$. Each droplet pattern was therefore represented by the discrete data set $(\chi_n,R_n)$. 
 The statistics of the droplet radius $R$, center-to-center spacing $\ell$, surface-to-surface gap $w$, and two-point density correlation function $g_2$ were calculated from these discrete particle data. Histograms of $R$, $\ell$, and $w$ were constructed using a bin width equal to one third of the corresponding standard deviation.

The structure factor $S(q,t)$ was computed directly from the 1D fluorescence-intensity field $I(d,t)$. To construct $I$ for each capillary, 2D microscopy images were sampled along the fitted longitudinal axis at 1-pixel intervals using bilinear interpolation (Fig.~\ref{sfig:intensity1D}(a)). To minimize pixel-scale noise and transverse droplet fluctuations, three parallel profiles with transverse offsets of $-1$, $0$, and $+1$ pixel were averaged (Fig.~\ref{sfig:intensity1D}(b)); time series of $I(d,t)$ (kymograph) are presented in Fig.~\ref{sfig:wholeTubes}(b). $S(q,t)$ was calculated from the power spectrum of the intensity fluctuations, $\delta I(d,t) = I(d,t) - \langle I(d,t) \rangle$. Before Fourier transformation, $\delta I(d,t)$ was multiplied by a Hann window to suppress spectral leakage due to the finite observation length.

\section{Estimation of the growth exponents}

Here, we describe in detail how the growth exponents $(\nu, \lambda)$ shown in Fig.~3 of the main text were estimated.
The early-time regime of the experiment contains dynamics that are not directly associated with the growth of the 1D droplet array, including droplet formation in the bulk and subsequent sedimentation.
To exclude these initial transients from the fitting procedure, we define $t_0=60$~min as the reference time and analyze only the dynamics for $t\ge t_0$.

The fitting procedure is based on the differential equation corresponding to a power-law growth $f\propto t^k$ which can be written as $ df/dt\propto f^{1-1/k}.$ 
Integrating this equation from the reference time $t_0$ gives
\begin{equation}
    f(t)=\left[f(t_0)^{1/k}+C(t-t_0)\right]^k,
\end{equation}
where $C$ is a constant. We directly fit this expression to the experimental data, with $f(t_0)$ fixed at its measured value and $C$ and $k$ treated as fitting parameters. The resulting exponent $k$ corresponds to $\nu$ for $f=\langle R\rangle$ and $\lambda$ for $f=\langle \ell \rangle$.

\section{Size-dependent droplet diffusivity}

\begin{figure*}
\centering
\includegraphics[width=0.7\textwidth]{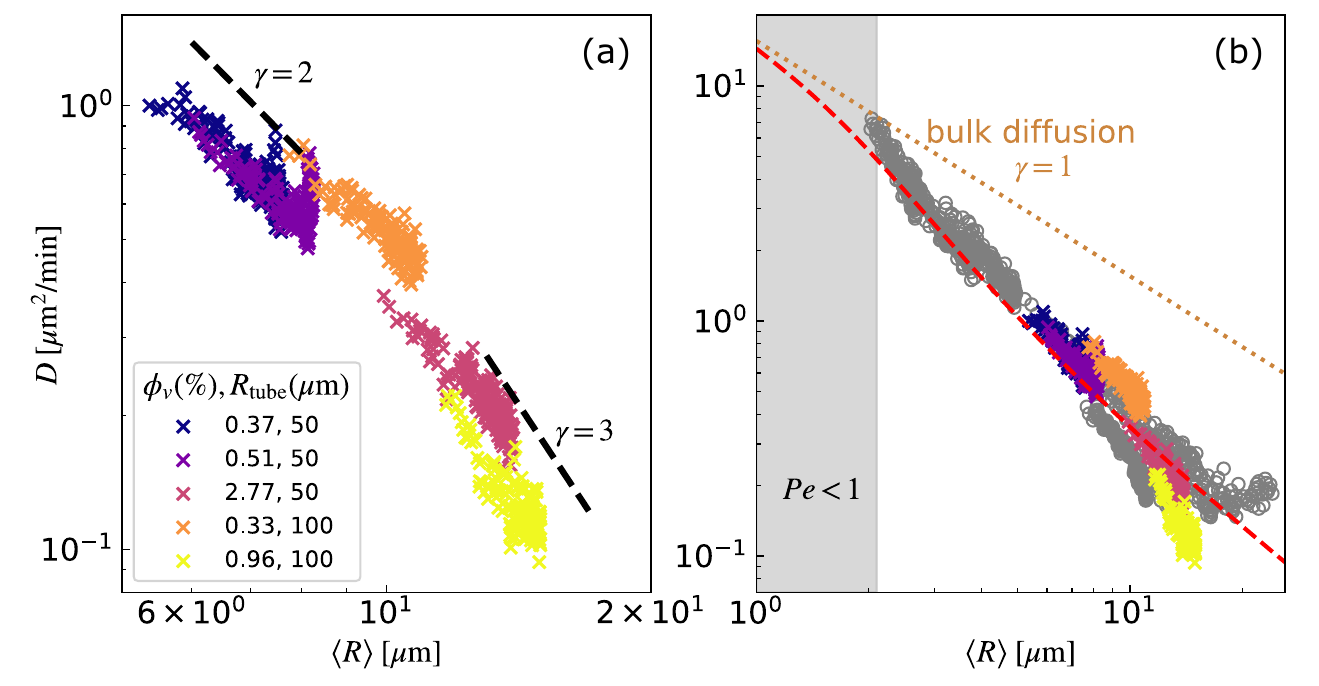}
\caption{
{\bf Size dependence of the droplet diffusion coefficient.} 
(a) Diffusion coefficient $D$ as a function of the mean droplet radius $\langle R\rangle$ for the droplets confined in the 1D cylindrical tube. 
(b) Comparison with the same DNA droplet system diffusing on a flat 2D glass substrate (gray circles).
The brown dotted line indicates the bulk diffusion coefficient predicted for a solid sphere in water at $27^\circ$C.
The red dashed curve accounts for the hydrodynamic influence of a nearby flat wall, which leads to a pronounced deviation from the bulk prediction when the gravitational Péclet number ($Pe$) is greater than unity.
See Ref.~\cite{tateno2026two} for details of these models.
}
\label{sfig:D_R}
\end{figure*}

The growth exponent $\lambda\approx0.35$ observed in Fig.~2 for
$\langle\ell\rangle\propto t^\lambda$ differs from the EIM prediction
$\lambda=1/2$, which assumes a size-independent particle diffusivity.
In the main text, we attribute this deviation to the size-dependent droplet mobility,
$D\propto\langle R\rangle^{-\gamma}$, and obtain the scaling prediction
\begin{equation}
    \lambda=\frac{3}{6+\gamma}.
\label{seq:lambda}
\end{equation}

Here, we directly estimate the size dependence of the diffusion coefficient by tracking the droplet positions and radii, $(X_n,Y_n,R_n)$, for each experimental trajectory.
For a given reference time $t_0$, droplet trajectories were constructed over a 30-min time window ($\Delta t=10$ min between successive frames).
Droplets in neighboring frames were matched by minimizing their displacement, subject to a tolerance on the change in radius.
Trajectories for which a consistent correspondence could not be established were excluded from the analysis.
The mean-squared displacement (MSD) was then evaluated as a function of lag time $t'$ within this window, and the diffusion coefficient was obtained from
\begin{equation}
    {\rm MSD}(t')=2Dt'.
\end{equation}
Repeating this procedure for different $t_0$ allowed us to determine $D(t_0)$ as a function of the mean droplet radius $\langle R\rangle(t_0)$.

Figure~\ref{sfig:D_R}(a) shows the resulting $D$--$\langle R\rangle$ relation for all experiments. 
The more dilute experiments are approximately described by
$D\propto R^{-\gamma}$ with $\gamma\approx2$, whereas $\gamma$ approaches $\sim3$ for the higher-concentration experiments.
These values correspond to Eq.~\ref{seq:lambda} for $\gamma=2 \sim 3$ (i.e., $\lambda = 1/3  \sim 3/8$) consistent with the experimentally observed value $\lambda\approx0.35$.

For comparison, Fig.~\ref{sfig:D_R}(b) also shows the same analysis performed for DNA droplets diffusing on a flat 2D glass substrate~\cite{tateno2026two}. The resulting size dependence agrees particularly well with that observed for the dilute experiments in the tube.
At higher droplet concentrations, however, the diffusivity decreases more strongly with increasing droplet size than on the flat substrate.
One possible origin of this difference is the curved geometry of the tube, which may increase the effective droplet--substrate contact area relative to that on a flat surface and thereby enhance the size dependence of the friction.

\section{Structure factor analysis} 
\begin{figure*}
\centering
\includegraphics[width=0.9\textwidth]{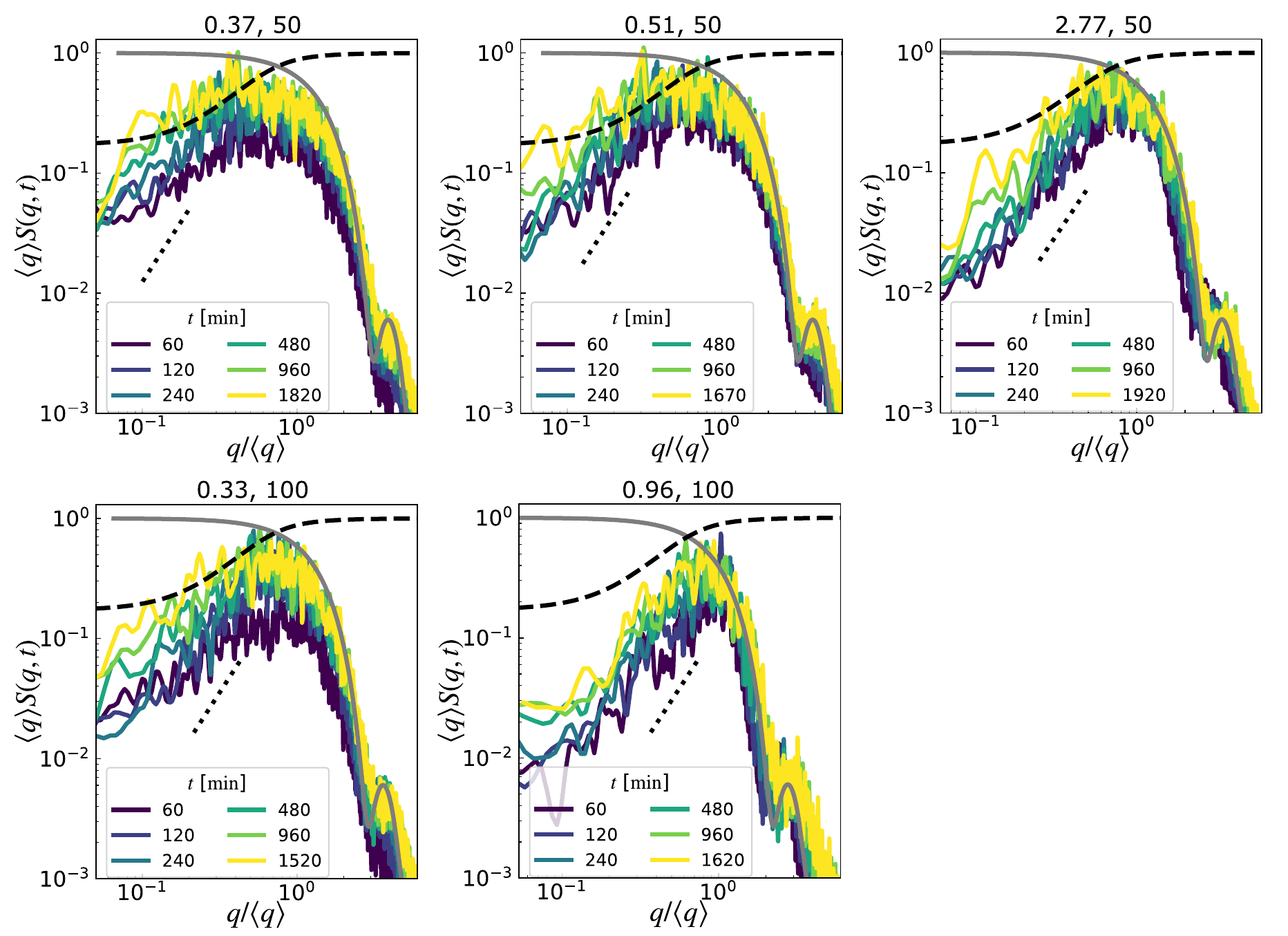}
\caption{
{\bf Structure factors $S(q,t)$ for all five experiments.} 
Data at different times are rescaled according to the dynamic-scaling form
$\langle q\rangle S(q,t)=s(q/\langle q\rangle)$, where $\langle q\rangle$ is the first moment of $S(q,t)$. 
The labels indicate $(\phi_v~[\%],\,R_{\rm tube}~[\mu{\rm m}])$ for each trajectory. 
The gray solid curve represents the intensity-weighted form factor expected for polydisperse spherical droplets projected onto the imaging plane, while the black dashed curve shows the EIM prediction for the point-particle structure factor obtained from the analytical two-point correlation function.
}
\label{sfig:sq_all}
\end{figure*}

Fig.~\ref{sfig:sq_all} shows the structure factors obtained for all five experiments. 
To compare their temporal evolution, we scale the wavenumber by the mean wavenumber
$\langle q\rangle$, defined from the normalized first moment of $S(q,t)$, and plot the corresponding scaled structure factor. 
A good data collapse is observed in the high-$q$ regime for all cases. Because $S(q,t)$ is strongly right-skewed, $\langle q\rangle$ is weighted toward the high-$q$ tail, and the scaling by $\langle q\rangle$ therefore preferentially collapses this regime. By contrast, the low-$q$ part of the spectrum progressively shifts toward smaller scaled wavenumbers. 
This shift accompanies the decrease in the droplet occupancy fraction,
$2\langle R\rangle/\langle\ell\rangle(=1-\phi_w)$, as successive collision--coalescence events increase the characteristic interdroplet spacing faster than the droplet radius.

The high-$q$ behavior is well accounted for by the droplet form factor.
The solid gray curve in Fig.~\ref{sfig:sq_all} represents the intensity-weighted form factor of 2D projections of uniformly fluorescent three-dimensional spheres, averaged over a Gaussian radius distribution with ${\rm CV}=0.09$. 
The polydispersity was estimated directly from the experimentally measured droplet-radius distribution (Fig.4(b)).

At low $q$, in contrast, the measured structure factor shows a pronounced suppression of long-wavelength fluctuations.
Over the experimentally accessible range, this behavior can be approximately described by $S(q)\propto q^\alpha $ with an effective exponent $\alpha$ between approximately 1 and 2.
The exponent tends to increase with droplet concentration, with the highest-concentration cases approaching an apparent $q^2$ behavior.

This low-$q$ suppression deviates from the asymptotic prediction of the point-particle EIM theory. 
Starting from the analytical EIM expression for the two-point density correlation function $g_2$ (Eq.~5 in the main text)~\cite{ben1998complete}, the corresponding structure factor is obtained as
\begin{equation}
\begin{aligned}
S(q,t)
&=
1+N(t)\int_{-\infty}^{\infty}
dr\,[g_2(r,t)-1]e^{-iqr} \\
&=
1+\frac{4}{\sqrt{\pi}} \int_0^\infty d\xi\,
\left[ -e^{-2\xi^2} +\sqrt{\pi}\,\xi e^{-\xi^2}\operatorname{erfc}(\xi)
\right] \cos(Q\xi),
\label{eq:Sk_def}
\end{aligned}
\end{equation}
where $Q=q\langle \ell \rangle$. 

As shown in Fig.~\ref{sfig:sq_all}, the EIM prediction exhibits an apparent slope of approximately $\alpha\simeq1$ over a limited intermediate-$q$ range, similar to that observed experimentally for the more dilute cases. 
This correspondence is also consistent with the better agreement between the experimental and the EIM $g_2$ in the dilute regime (Fig.3).
Importantly, however, the EIM structure factor approaches a finite constant as $q\rightarrow0$ and therefore does not capture the continued low-$q$ suppression observed experimentally.
Moreover, in the higher-concentration cases, the regime resembling $\alpha\simeq1$ becomes much less apparent, and an approximately $\alpha \approx 2$ behavior dominates the accessible low-$q$ range.
Such strong suppression, particularly the apparent scaling $q^2$, is reminiscent of hyperuniform-like behavior reported in a variety of mass-conserving nonequilibrium systems~\cite{tomita1991preservation, hexner2017noise, wilken2023spatial, de2024hyperuniformity, maire2025hyperuniformity}.
Understanding how reaction-induced correlations, finite particle size, and mass conservation combine to produce these large-scale fluctuations remains an interesting open problem.



\end{document}